\documentclass[12pt]{article}
\usepackage[margin=25mm]{geometry}
\usepackage[T1]{fontenc}
\usepackage{lmodern}
\usepackage{amsmath,amssymb,amsthm}
\usepackage{graphicx}
\usepackage{natbib}
\usepackage{placeins}
\usepackage{booktabs,multirow}
\usepackage{caption}
\usepackage{enumitem}
\usepackage{url}
\usepackage[colorlinks,breaklinks,linkcolor=blue,citecolor=blue,urlcolor=blue]{hyperref}
\hypersetup{
  pdftitle={Identifiable Learning from Positive and Unlabeled Data via a Block Additive Density Ratio Model},
  pdfauthor={Chenyang Li, Wangli Xu, Peijun Sang},
  pdfkeywords={Positive and unlabeled learning, Density ratio model, Neural networks}
}
\newtheorem{theorem}{Theorem}[section]
\newtheorem{lemma}[theorem]{Lemma}

\newtheorem{proposition}[theorem]{Proposition}
\theoremstyle{remark}
\newtheorem{definition}[theorem]{Definition}
\theoremstyle{definition}
\newtheorem{remark}{Remark}
\newtheorem{assumption}{Assumption}

\newcommand{\mF}{\mathcal{F}}
\newcommand{\mD}{\mathcal{D}}
\newcommand{\mW}{\mathcal{W}}
\newcommand{\mU}{\mathcal{U}}
\newcommand{\mS}{\mathcal{S}}
\newcommand{\mB}{\mathcal{B}}

\providecommand{\keywords}[1]{%
  \small
  \noindent\hspace{10pt}\textbf{\textit{Keywords---}} #1\par
}

\title{Identifiable Learning from Positive and Unlabeled Data via a Block Additive Density Ratio Model}
\author{Chenyang Li$^{1}$, Wangli Xu$^{1,}$\thanks{Correspondence to Wangli Xu (\href{mailto:wlxu@ruc.edu.cn}{wlxu@ruc.edu.cn}) and Peijun Sang (\href{mailto:peijun.sang@uwaterloo.ca}{peijun.sang@uwaterloo.ca}).},
  and Peijun Sang$^{2,}$\footnotemark[1]\\
  \small $^{1}$Center for Applied Statistics and School of Statistics, Renmin University of China\\
  \small $^{2}$Department of Statistics and Actuarial Science, University of Waterloo}
\date{}

\begin{document}
\maketitle

\begin{abstract}
Under the density ratio framework, positive and unlabeled learning aims to identify the mixture proportion and the density ratio function from labeled positive observations and an unlabeled sample, but neither is generally identifiable without additional assumptions. Existing identifiable density ratio models often impose restrictive linear or additive structures that cannot capture complex interactions among covariates. In this paper, we propose a block additive density ratio model that allows nonlinear interactions within covariate blocks while preserving identifiability. We establish identifiability under suitable conditions without requiring prior knowledge of the block partition. We further prove that the model assumption is sharp for identification, as allowing even a single cross-block interaction can lead to nonidentifiability. For estimation, we combine empirical likelihood with block structured ReLU neural networks and develop a generalized EM algorithm. We further establish approximation bounds, consistency, convergence rates, and asymptotic normality for the estimators. Numerical experiments demonstrate improved estimation and classification performance compared with existing linear and additive methods, particularly in the presence of nonlinear interactions. Real data applications to surveys of undeclared work and ecological species occurrence data further illustrate the practical utility of the proposed framework.
\end{abstract}


\section{Introduction}
\label{sec:introduction}

Positive and unlabeled (PU) learning arises when positive cases can be reliably identified, whereas the remaining observations have unknown class labels and may contain both positive and negative cases.
This structure arises naturally in surveys of sensitive behavior. For example, the European Commission's Special Eurobarometer Survey 402 investigates undeclared work, defined as paid activities that are legal in nature but deliberately concealed from public authorities \citep{arezzo2024}. Respondents who acknowledge engaging in undeclared work provide labeled positive observations, whereas those who deny participation or decline to respond may include both participants and nonparticipants. Consequently, the proportion of affirmative responses may underestimate the true prevalence of undeclared work, potentially affecting regulatory assessments and policy decisions. A similar structure arises in ecology, where opportunistically collected species occurrence records provide confirmed presences, while randomly sampled background locations have unknown presence status and may contain both presences and absences \citep{elith2020}.

To formalize this setting, let $X\in[0,1]^p$ denote a covariate vector and $Y\in\{0,1\}$ its underlying class label, with $Y=1$ indicating a positive outcome. We observe a labeled sample $\{(X_i,1):i=1,\ldots,n_0\}$ and an unlabeled sample $\{X_i:i=n_0+1,\ldots,n\}$, whose labels are unavailable. Write $n_1=n-n_0$. Under the selected completely at random (SCAR) assumption, labeled positives and positives in the unlabeled sample share the same covariate distribution \citep{elkan2008learning}. The two samples are independent and satisfy
\begin{align}
X_1,\ldots,X_{n_0}
&\overset{\mathrm{iid}}{\sim} g_0(x), \nonumber \\
X_{n_0+1},\ldots,X_n
&\overset{\mathrm{iid}}{\sim} q_0(x)
=
\pi_0g_0(x)+(1-\pi_0)h_0(x), \label{data}
\end{align}
where $g_0(x)$ and $h_0(x)$ are the positive and negative class covariate densities, respectively, and $\pi_0\in(0,1)$ is the positive proportion in the unlabeled population.
In the survey example, $X$ includes demographic and economic characteristics and attitudes toward regulatory compliance, while $Y$ indicates participation in undeclared work. In the ecological example, $X$ records environmental characteristics and $Y$ indicates species presence.
Our objectives are to estimate $\pi_0$ and the log density ratio $\log(g_0(x)/h_0(x))$ in model \eqref{data}, and predict the missing labels.

A fundamental difficulty is that $\pi_0$ and  $\log\{g_0(x)/h_0(x)\}$ are not identifiable without additional restrictions.
The observed PU data uniquely determine the positive class density $g_0(x)$ and the unlabeled density $q_0(x)$. However, the decomposition $q_0(x)=\pi_0g_0(x)+(1-\pi_0)h_0(x)$ is not unique. Specifically, for any $0<\pi<\pi_0$, we can construct an alternative density $h_\pi(x)=\{(\pi_0-\pi)g_0(x)+(1-\pi_0)h_0(x)\}/(1-\pi)$ such that $q_0(x)=\pi g_0(x)+(1-\pi)h_\pi(x)$. Thus, the alternative pair $(\pi,h_\pi(\cdot))$ yields the same observed data distribution, rendering both $\pi_0$ and $\log\{g_0(x)/h_0(x)\}$ generally unidentifiable.
To address this nonidentifiability, existing methods can be broadly classified into two categories. The first relies on nonparametric mixture proportion estimation under irreducibility or related separation conditions \citep{blanchard2010novelty,scott2015rate,ramaswamy2016mixture}. But irreducibility is an untestable identification assumption \citep{blanchard2010novelty}.
The second imposes structural assumptions on the density ratio $g_0(x)/h_0(x)$ and adopts likelihood based estimation. A classical example is the linear exponential tilting model $\log\{g_0(x)/h_0(x)\}=\alpha_0+x^\top\beta_0$ \citep{lancaster1996case}, with subsequent developments for high dimensional data \citep{song2020pulasso} and settings where labeled and unlabeled positives have different covariate distributions \citep{liu2025positive}. More recently, \citet{sang2025additive} proposed a generalized additive density ratio model $\log\{g_0(x)/h_0(x)\}=\alpha_0+\sum_{j=1}^p u_{0j}(x_j)$ and established identifiability under nondegeneracy conditions. Although this model accommodates nonlinear effects of individual covariates, its additive structure excludes interactions among covariates in the density ratio, which can be restrictive in practice.

We use a Gaussian toy example solely to illustrate the restrictions imposed by these models. Suppose that $X\mid Y=k\sim N_p(\mu_k,\Sigma_k)$, where $\Sigma_k$ is positive definite for $k=0,1$. That is, $g_0(x)$ and $h_0(x)$ are the probability density functions of
$N_p(\mu_1,\Sigma_1)$ and $N_p(\mu_0,\Sigma_0)$, respectively. The log density ratio is
\begin{equation}\label{toy_model}
\log\{g_0(x)/h_0(x)\}=0.5 x^\top (\Sigma_0^{-1}-\Sigma_1^{-1}) x+(\Sigma_1^{-1}\mu_1-\Sigma_0^{-1}\mu_0)^\top x+c,
\end{equation}
where $c$ is a constant. The linear model in (\ref{toy_model}) requires $\Sigma_0^{-1}=\Sigma_1^{-1}$, or equivalently, $\Sigma_0=\Sigma_1$. Thus, it only allows $g_0(x)$ and $h_0(x)$ to differ in their mean vectors,
while assuming identical covariance matrices.
The additive model requires only that $(\Sigma_0^{-1})_{ij}=(\Sigma_1^{-1})_{ij}$ for all $i\ne j$, so that $(\Sigma_0^{-1}-\Sigma_1^{-1})$ is diagonal. This condition implies that the two Gaussian distributions
share the same conditional independence graph, while allowing
their conditional variances to differ.
Without these restrictions, $\Sigma_0^{-1}$ and $\Sigma_1^{-1}$ may differ in every entry, allowing all pairwise interactions. As the construction of $(\pi,h_\pi(\cdot))$ above shows, identification fails in the unrestricted PU model. The models discussed above leave an intermediate case unexplored.
Rather than requiring all off-diagonal entries of the precision  $\Sigma_0^{-1}$ and $\Sigma_1^{-1}$ to be identical or allowing them to differ without restriction, we consider an intermediate setting
in which some off-diagonal entries are identical while others are allowed
to differ. For example, consider the  block structures
$\Sigma_0^{-1}=\left(\begin{smallmatrix}
\Omega_{01} & \Omega_{03}\\
\Omega_{03}^\top & \Omega_{02}
\end{smallmatrix}\right)$
and
$\Sigma_1^{-1}=\left(\begin{smallmatrix}
\Omega_{11} & \Omega_{03}\\
\Omega_{03}^\top & \Omega_{12}
\end{smallmatrix}\right)$,
where $\Omega_{03}$ is the common off-diagonal block,
while the corresponding diagonal blocks
$\Omega_{01}$ and $\Omega_{11}$, as well as
$\Omega_{02}$ and $\Omega_{12}$, are allowed to differ. This matrix structure is equivalent to a block additive structure of the log density ratio $\log\{g_0(x)/h_0(x)\}$ with respect to the corresponding partition of the covariates.

Motivated by this observation, we ask whether $\pi_0$ and $\log\{g_0(x)/h_0(x)\}$ remain identifiable in an intermediate setting between the additive density ratio model and the unrestricted PU model. To address this question, we propose the following more general block additive density ratio assumption. For an unknown partition $\{S_1,\ldots,S_B\}$ of the covariate index set $[p]=\{1,\ldots,p\}$ into $B\geq 2$ nonempty blocks, assume
\begin{align} \label{eq:blockmodel}
\log\left\{\frac{g_0(x)}{h_0(x)}\right\}
=
\alpha_0+\eta_0(x),
\qquad
\eta_0(x)
=
\sum_{b=1}^B f_{0b}(x_{S_b}),
\end{align}
where the block functions $f_{0b}(\cdot)$ for $b=1,...,B$ are nonparametric and centered. The assumption permits nonlinear interactions within blocks while retaining additivity across blocks, which is the essential difference between the proposed structure and the multi-index model.
It does not require independence between covariate blocks. We prove that the mixture proportion $\pi_0$ and the log density ratio $\log\{g_0(x)/h_0(x)\}$ are identifiable under some mild conditions even when the block partition is unknown.
Model \eqref{eq:blockmodel} has a shallow hierarchical composition structure \citep{schmidthieber2020nonparametric}, with multivariate block functions combined through a linear summation map. Previous studies have investigated the approximation of hierarchical compositional functions using neural networks \citep{schmidthieber2020nonparametric,kohler2021rate,yan2025deep}. These results indicate that the approximation rate depends on the smoothness and dimensions of the component functions rather than the ambient dimension $p$. In particular, favorable rates can be achieved in high dimensional settings when the component functions are sufficiently smooth relative to their dimensions. However, these studies were mainly conducted in the context of nonparametric regression and are not directly applicable to PU learning with identifiability requirements. To bridge this gap, we develop a block structured ReLU network that preserves the block structure required for identifiability while exploiting the hierarchical compositional structure for estimation, even when the block partition is unknown.

To deal with the missing label in the unlabelled group for efficiently estimating the mixture proportion and the density ratio, we develop a generalized EM algorithm that combines empirical likelihood profiling for the nuisance parameter and deep neural networks for the block additive density ratio. Our contributions are summarized as follows.
\begin{enumerate}
    \item \textbf{A flexible and sharp identification model.} We propose a block additive density ratio model that relaxes the conventional additive assumption by allowing nonlinear interactions among covariates within blocks. We establish identifiability of the mixture proportion and the log density ratio under suitable regularity conditions without requiring independence across blocks or prior knowledge of the block partition. We further establish the sharpness of the proposed assumption by showing that allowing even a single additional cross-block interaction renders the enlarged model class nonidentifiable.

    \item \textbf{Block structured neural networks and asymptotic theory.} We develop a block ReLU neural network framework that incorporates the block additive structure of the log density ratio while accommodating an unknown block partition. We establish neural approximation and empirical process bounds and derive consistency and convergence rates for the proposed estimators, as well as asymptotic normality for the mixture proportion estimator. In particular, the approximation rate is governed by the smoothness and dimensions of the component blocks, while the additional empirical process complexity arising from searching over partitions is explicitly controlled. For high dimensional settings, we further develop an efficient partition search procedure based on the straight-through estimator (STE) that uses surrogate gradients to guide discrete partition updates within a generalized EM framework.

    \item \textbf{Statistical inference in numerical studies.} We conduct extensive simulation studies to evaluate the finite sample performance of the proposed method under various nonlinear and high dimensional settings. The results demonstrate that the proposed method generally outperforms existing approaches in estimating the mixture proportion, recovering the log density ratio, and classifying unlabeled observations, particularly in the presence of complex nonlinear interactions. Since the asymptotic variance of the mixture proportion estimator is difficult to compute directly, we employ bootstrap to construct confidence intervals for mixture proportion and examine their empirical coverage. Finally, we illustrate the practical utility of the proposed method through two real data applications involving undeclared work and species occurrence.
\end{enumerate}

The remainder of the article is organized as follows. Section~\ref{sec:block-model} presents the model, identifiability, and neural approximation. Sections~\ref{sec:likelihood_estimation} and~\ref{sec:em_algorithm} develop estimation and computation. Section~\ref{sec:theory} establishes the asymptotic theory, and Section~\ref{sec:simulation} presents numerical studies.
We use the following notation throughout the paper. For any $S\subseteq[p]$, let $|S|$ denote its cardinality and $x_S$ denote the subvector of $x$ indexed by $S$. Write $x_{-j}$ for the subvector obtained by removing the $j$th coordinate of $x$. Let $P_X$ denote the marginal distribution of $X$ in the pooled sample. For a function $f$, define $\|f\|_\infty=\sup_x|f(x)|$ and $\|f\|_{L_2(P_X)}=\{\int f^2(x)\,\mathrm{d}P_X(x)\}^{1/2}$. For two positive sequences $a_n$ and $b_n$, we write $a_n\lesssim b_n$ if $a_n\leq Cb_n$ for some constant $C>0$ independent of $n$, and $a_n\asymp b_n$ if both $a_n\lesssim b_n$ and $b_n\lesssim a_n$ hold. The notation $\widetilde O_p(\cdot)$ suppresses logarithmic factors.

\section{Model and Neural Network}\label{sec:block-model}
This section develops the structural model and neural network class for the subsequent analysis. Section \ref{subsec:model} specifies the block structure of the log density ratio $\log \{g_0(x)/h_0(x)\}$, establishes an identifiability result, and states the smoothness assumptions on the block components. Section \ref{subsec:NN} introduces the block ReLU network class  for estimation and gives an upper bound on the approximation error.

\subsection{Model and Hölder Smoothness}\label{subsec:model}

Given $B \geq 2$, let $\mathcal{C}=\{S_1,\ldots,S_B\},$ $
\varnothing\neq S_b\subseteq [p]$,
be a  collection of coordinate blocks that satisfies $S_j \cap S_k = \varnothing$ for $j\neq k$. For
\(x=(x_1,\ldots,x_p)^\top\), let
\(x_{S_b}\) denote the subvector of \(x\) whose
coordinates are indexed by \(S_b\).

\begin{assumption}[Block additive hierarchical density ratio]
\label{ass:block-model}
The true log density ratio admits the representation
\begin{align}
\log\left\{\frac{g_0(x)}{h_0(x)}\right\}
=
\alpha_0+\eta_0(x), \text{ where }
\eta_0(x)
=
\sum_{b=1}^{B} f_{0b}(x_{S_b}). \label{model}
\end{align}
For each \(b=1,\ldots,B\), \(f_{0b}(\cdot)\) is an unknown nonparametric
function defined on the support of \(x_{S_b}\) and satisfies
the centering constraint
$\int f_{0b}(x_{S_b})
\,\mathrm{d}x_{S_b}
=0$ for identification of $\alpha_0$ and $f_{0b}(\cdot)$'s.
\end{assumption}

\begin{remark}[Additive models and hierarchical interpretation]
\label{rem:hierarchical-model}
The block structured density ratio model in
Assumption~\ref{ass:block-model} encompasses the generalized additive
density ratio model proposed in \cite{sang2025additive} as a special case. Specifically, by taking
\(B=p\) and \(S_b=\{b\}\) for \(b \in [p]\), the model reduces to
\(\eta_0(x)=\sum_{j=1}^{p}f_{0j}(x_j)\).
More generally, the block structured model allows arbitrary nonlinear interactions among the coordinates within each
block \(S_b\), while the effects associated with different blocks are
combined additively.

The proposed model can also be viewed as a shallow hierarchical
composition model \citep{schmidthieber2020nonparametric, yan2025deep}. Define the block specific inner functions
\(H_{0b}(x)=f_{0b}(x_{S_b})\), for
\(b=1,\ldots,B\), and the outer function
\(G_0(z_1,\ldots,z_B)=\sum_{b=1}^{B}z_b\). Then
$\eta_0(x)
=
G_0\bigl(
H_{01}(x),\ldots,H_{0B}(x)
\bigr).$
Thus, the model is a 2 layers, or shallow, hierarchical composition
model. The first layer extracts nonlinear block specific features from
subsets of the original coordinates, and the root node linearly
aggregates the resulting features.

\end{remark}

Under Assumption~\ref{ass:block-model} and some additional regularity conditions, the mixture proportion $\pi_0$, the intercept $\alpha_0$, and the nonparametric component $\eta_0(\cdot)$ of the log density ratio $\log\{g_0(x)/h_0(x)\}=\alpha_0+\eta_0(x)$ are identifiable from the observed PU data. The result is formalized in the following theorem.

\begin{theorem}[Identifiability]
\label{thm:block-identifiability}
Suppose $p\geq 2$, $B\geq 2$, and $\pi_0\in(0,1)$, and assume that $g_0(\cdot)$ and $h_0(\cdot)$ in (\ref{data}) are strictly positive on $[0,1]^p$. Suppose that Assumption~\ref{ass:block-model} holds with continuous block component functions. Assume further that every coordinate is active in $\eta_0(\cdot)$: for each $j\in [p]$, there exist $x_{-j}\in[0,1]^{p-1}$ and $u_j,v_j\in[0,1]$ such that
$\eta_0(u_j,x_{-j})\neq\eta_0(v_j,x_{-j}).$
Then, within the model class satisfying Assumption~\ref{ass:block-model} while allowing the admissible block partition to be unknown, the observed data distribution uniquely identifies $\pi_0$,  $\alpha_0$, and  $\eta_0(\cdot)$ in (\ref{model}) up to equality almost everywhere under Lebesgue measure on $[0,1]^p$.
\end{theorem}

Theorem \ref{thm:block-identifiability} shows that identification does not require knowledge of the specific block partition or the individual block functions.
Although the finest block structure needs not be identifiable, the aggregate function $\eta_0(\cdot)$, together with $\pi_0$ and $\alpha_0$, remains uniquely identified. Despite its flexibility, there still leaves a gap between the proposed model and the unrestricted PU model due to the exclusion of cross-block interactions. We therefore investigate whether this restriction can be further relaxed while preserving identifiability. The following theorem shows that allowing even a single additional cross-block interaction renders the enlarged model nonidentifiable.

\begin{theorem}[Sharpness of identifiability assumption]\label{thm:block-sharpness}
Under the regularity conditions of Theorem~\ref{thm:block-identifiability}, the block additive structure in Assumption~\ref{ass:block-model} is sharp for identification. Specifically, consider the enlarged model that allows a single additional cross-block interaction,
\[
\log\frac{g_0(x)}{h_0(x)}=\alpha_0+\sum_{b=1}^{B}f_{0b}(x_{S_b})+h_{ij}(x_i,x_j),
\]
where $h_{ij}(\cdot)$ is an unknown continuous and centered bivariate function and $i$ and $j$ are two unknown indices belonging to different blocks. Then neither $\pi_0$ nor $\log\{g_0(x)/h_0(x)\}$ is identifiable over the enlarged model class.
\end{theorem}

Theorem~\ref{thm:block-sharpness} shows that even a single cross-block interaction can destroy identifiability, despite the remaining restrictions on interactions across blocks. In Section~S.2.2 of the supplementary material, we construct a counterexample to illustrate this result. Remarkably, this failure of identification underscores the sharpness of Assumption~\ref{ass:block-model} with respect to cross block interactions.

To quantify the regularity of the block component functions and facilitate the subsequent approximation analysis, we impose a standard H\"older smoothness condition below.
\begin{definition}[Hölder space $C^s(\Sigma)$]
Let $s$ be a positive number and $\beta=\lfloor s \rfloor$ be the largest integer strictly smaller
than $s$. The $s$-Hölder norm of a function $f(\cdot):\Sigma\to\mathbb{R}$ is defined as
\[
\|f(\cdot)\|_{C^s}
=
\sum_{\alpha:\,|\alpha|<s}
\left\|\partial^\alpha f(\cdot)\right\|_{\infty}
+
\sum_{\alpha:\,|\alpha|=\lfloor s \rfloor}
\sup_{\substack{x,x'\in\Sigma\\x\neq x'}}
\frac{
\left|\partial^\alpha f(x)-\partial^\alpha f(x')\right|
}{
\|x-x'\|^{s-\lfloor s \rfloor}
},
\]
where $\partial^\alpha
:=
\partial_1^{\alpha_1}
\partial_2^{\alpha_2}
\cdots
\partial_d^{\alpha_d},
\quad
|\alpha|
:=
\alpha_1+\alpha_2+\cdots+\alpha_d,$ with $\alpha=(\alpha_1,\ldots,\alpha_d)\in\mathbb{N}^d$. The Hölder space $C^s(\Sigma)$ consists of all functions for which the
$s$-Hölder norm is finite. Typical examples include Lipschitz functions and
continuously differentiable functions on a compact set.
\end{definition}

\begin{assumption}[Hölder smoothness]
\label{ass:hierarchical-smoothness}
For every block $b$, the component $f_{0b}(\cdot)$ belongs to $C^{h_b}([0,1]^{|S_b|})$ for a given positive number $h_b$, and $\|f_{0b}(\cdot)\|_{C^{h_b}} \le M$ for some constant $M>0$.
\end{assumption}

Neural networks are well suited for approximating and estimating functions in H\"older classes, with approximation rates adapting to their smoothness and input dimension. Therefore, Assumption \ref{ass:hierarchical-smoothness} is widely adopted in the literature of nonparametric regression with deep neural networks; see \cite{schmidthieber2020nonparametric}, \cite{kohler2021rate}, \cite{yan2025deep} and reference therein.
However, it should be noted that the existing framework for deep neural networks is not applicable to our problem since it does not account for the unknown block structure in model \eqref{eq:blockmodel}.
To achieve flexible estimation while preserving the block structure required for identifiability, we next develop a novel block ReLU network class for \(\eta_0(\cdot)\) in (\ref{model}).

\subsection{Block ReLU Neural Network}
\label{subsec:NN}
The nonparametric component is approximated by feedforward neural networks with the rectified linear unit (ReLU) activation $\sigma(t)=\max\{0,t\}$. For each input dimension $d$, let $\mF_{n,d}=\mF_{\mD,\mW,\mU,\mS,\mB,d}$ denote a class of ReLU networks from $\mathbb{R}^d$ to $\mathbb{R}$ with depth $\mD$, width $\mW$, neuron count $\mU$, network size $\mS$, and uniform bound $\mB$. In particular, every $f_{\boldsymbol{\phi}}(\cdot)\in\mF_{n,d}$ satisfies $\|f_{\boldsymbol{\phi}}(\cdot)\|_\infty\leq\mB$. The architectural quantities $\mD$, $\mW$, $\mU$, and $\mS$ may depend on the sample size $n$, although this dependence is suppressed in the notation unless it is needed explicitly.

A fully connected network in $\mF_{n,d}$ has layer width vector $(p_0,p_1,\ldots,p_{\mD},p_{\mD+1})$, where $p_0=d$, $p_{\mD+1}=1$, and $p_j$ is the number of neurons in the $j$th hidden layer. Its output can be written as
$
f_{\boldsymbol{\phi}}(x)
=
\mathcal{L}_{\mD}\circ\sigma\circ\mathcal{L}_{\mD-1}\circ\sigma\circ\cdots\circ\sigma\circ\mathcal{L}_0(x),
$
where $\mathcal{L}_j(u)=W_j u+b_j$, with $W_j\in\mathbb{R}^{p_{j+1}\times p_j}$ and $b_j\in\mathbb{R}^{p_{j+1}}$, and $\sigma$ is applied componentwise. For this architecture, the width, neuron count, and number of trainable parameters are respectively
\begin{align*}
\mW
=
\max_{1\leq j\leq\mD}p_j, \enspace
\mU
=
\sum_{j=1}^{\mD}p_j, \enspace
\mS
=
\sum_{j=0}^{\mD}p_{j+1}(p_j+1).
\end{align*}
More generally, $\mF_{n,d}$ also allows feedforward networks with sparse connectivity. Such networks can be represented through the same layered architecture with selected connections removed, or equivalently with the corresponding weights fixed at zero. In this case, $\mS$ refers to the number of active trainable parameters rather than the number of parameters in the fully connected architecture.

To accommodate the unknown block structure, we construct a block ReLU network sieve using two subnetworks with complementary coordinate masks. As explained in Remark \ref{rem:two-block} below, this two block architecture is compatible with the block additive restriction underlying identification, even when the true partition contains more than two blocks, i.e., $B > 2$.
Let $\mathbf{1}_p$ denote the $p$-dimensional vector of ones and define
\begin{equation}\label{eq:zp}
\mathcal{Z}_p:=\{z\in\{0,1\}^p:z_1=1,\ z\neq\mathbf{1}_p\}.
\end{equation}
The restriction $z_1=1$ fixes the labeling of the two blocks, whereas $z\neq\mathbf{1}_p$ guarantees that both blocks are nonempty. The neural network class constructed to estimate $\eta_0(\cdot)$ is defined as
\begin{equation}\label{eq:function-class}
\begin{aligned}
\mF_n^0 := \{\,\eta(\cdot):\ &\eta(x)=f_{\boldsymbol{\phi}_1}(z\odot x)+g_{\boldsymbol{\phi}_2}((\mathbf{1}_p-z)\odot x),\\
&z\in\mathcal{Z}_p,\quad f_{\boldsymbol{\phi}_1},g_{\boldsymbol{\phi}_2}\in\mF_{n,p},\quad \|\eta\|_\infty\leq M_\eta\,\},
\end{aligned}
\end{equation}
where $M_\eta$ is a fixed and sufficiently large constant. Both component functions in (\ref{eq:function-class}) are required to be individually centered.
Here, $\odot$ denotes componentwise multiplication, and the two subnetworks are parameterized independently. Although each subnetwork depends only on the coordinates selected by its corresponding mask, its formal input dimension remains $p$, so both subnetworks belong to $\mF_{n,p}$. Equivalently, the masking operation can be absorbed into the first layer weight matrices, with the connections associated with coordinates outside the corresponding block constrained to zero. The two subnetworks are combined only through their additive outputs, allowing nonlinear interactions within each block while excluding interactions between the two blocks.
The class $\mathcal{F}_n^0$ serves as the sieve for estimating $\eta_0(\cdot)$ in (\ref{model}).

\begin{remark}[Two blocks representation and compatibility with identification]
\label{rem:two-block}
For any admissible partition $\{S_1,\ldots,S_B\}$ with $B\geq 2$, choose a partition $\{I_1,I_2\}$ of $\{1,\ldots,B\}$ into two nonempty groups and define $T_k=\bigcup_{b\in I_k}S_b$ for $k=1,2$. Then
\[
\eta_0(x)=F_{01}(x_{T_1})+F_{02}(x_{T_2}), \qquad F_{0k}(x_{T_k})=\sum_{b\in I_k}f_{0b}(x_{S_b}).
\]
Thus, any admissible block additive representation can be reduced to two blocks. Moreover, every function in $\mathcal F_n^0$ is additive between two complementary groups of covariates. After centering the component functions and absorbing the associated constants into the intercept, the proposed neural network sieve  $\mathcal{F}_n^0$ retains the structural restriction used for identification without requiring the original partition to be known or recovered.
\end{remark}

Building on the neural network approximation results in \cite{yan2025deep}, we obtain the following approximation bound for the proposed block ReLU network class.

\begin{lemma}[Approximation error]
\label{lem:approximation}
Suppose Assumptions~\ref{ass:block-model} and~\ref{ass:hierarchical-smoothness} hold and let
\[
\gamma_0 := \min_{1\le b\le B} \{h_b/|S_b|\},
\]
where $h_b$ is specified in Assumption \ref{ass:hierarchical-smoothness}.
For any integers \(L,N\ge 3\), there exists a block ReLU network
\(\eta_{L,N}(\cdot)\in\mathcal F_n^0\) with
$\mD \lesssim L\log L,$ $
\mW \lesssim N\log N,$
and $\mS \lesssim LN^2\log L(\log N)^2,$
such that
\[
\|\eta_{L,N}(\cdot)-\eta_0(\cdot)\|_\infty
\lesssim
(LN)^{-2\gamma_0}.
\]
\end{lemma}

Lemma \ref{lem:approximation} highlights that the ambient dimension $p$ does not directly determine the approximation error bound. Even in high dimension settings, the approximation error can remain small when the component blocks have moderate dimensions and sufficient smoothness. In particular, the rate is governed by $\gamma_0=\min_{1\le b\le B} h_b/|S_b|$, and therefore depends only on the least favorable smoothness to dimension ratio among the blocks.

\section{Likelihood Based Estimation}
\label{sec:likelihood_estimation}

In this section,  we develop a profile likelihood for the mixture proportion $\pi_0$ and density ratio ${g_0(x)}/{h_0(x)}$. To deal with the nuisance parameter $h(\cdot)$, we adopt an empirical likelihood estimation approach similar to that of \cite{sang2025additive}.
In Section~\ref{sec:em_algorithm}, we develop an EM-type algorithm to optimize this profile likelihood.

Recall that  $n_0$ denotes the number of labeled positive observations, and  $n_1=n-n_0$ denotes the number of unlabeled observations. Under the density ratio model in (\ref{model}), the true density ratio satisfies $\omega_0(x)=g_0(x)/h_0(x)=\exp\{\alpha_0+\eta_0(x)\}$. For any pair $(\alpha,\eta(\cdot))$, define $\omega_{\alpha,\eta}(x)=\exp\{\alpha+\eta(x)\}$.

The observed data likelihood is
\begin{align}
\begin{split} \label{eq:obs-lik}
L_n(\pi,\omega_{\alpha, \eta}(\cdot),h(\cdot))&=\prod_{i=1}^{n_0}g(x_i)\prod_{i=n_0+1}^{n}\{\pi g(x_i)+(1-\pi)h(x_i)\}\\
&=\left\{\prod_{i=1}^{n}h(x_i)\right\}\left\{\prod_{i=1}^{n_0}\omega_{\alpha,\eta}(x_i)\right\}\prod_{i=n_0+1}^{n}\{\pi\omega_{\alpha,\eta}(x_i)+1-\pi\}.
\end{split}
\end{align}
Direct maximization would require estimating $h(x)$, which is not a primary inferential target and may be difficult to estimate in moderate or high dimensions. We therefore reformulate the likelihood through empirical likelihood profiling.

Assign probability masses $p_i=h(x_i)$ to the observed covariate values under the empirical distribution associated with $h(x)$. Since both $h(x)$ and $g(x)=\omega_{\alpha,\eta}(x)h(x)$ must integrate to one, the admissible empirical masses belong to
\begin{equation}\label{eq:restrict-class}
\begin{aligned}
\mathcal{C}_n(\alpha,\eta(\cdot))=\left\{(p_1,\ldots,p_n):p_i>0,\ \sum_{i=1}^{n}p_i=1,\ \sum_{i=1}^{n}p_i\omega_{\alpha,\eta}(x_i)=1\right\}.
\end{aligned}
\end{equation}
The empirical log likelihood is
\begin{align*}
\ell_n(\pi,\alpha,\eta(\cdot),\boldsymbol{p})=\sum_{i=1}^{n}\log p_i+\sum_{i=1}^{n_0}\log\omega_{\alpha,\eta}(x_i)+\sum_{i=n_0+1}^{n}\log\{\pi\omega_{\alpha,\eta}(x_i)+1-\pi\},
\end{align*}
where $\boldsymbol{p}=(p_1,\ldots,p_n)^\top\in\mathcal{C}_n(\alpha,\eta(\cdot))$. Maximizing with respect to $\boldsymbol{p}$ gives $p_i=1/\bigl[n\{1+\lambda(\omega_{\alpha,\eta}(x_i)-1)\}\bigr]$ for $i=1,\ldots,n$, where the Lagrange multiplier $\lambda$ satisfies $\sum_{i=1}^{n}\{\omega_{\alpha,\eta}(x_i)-1\}/[1+\lambda\{\omega_{\alpha,\eta}(x_i)-1\}]=0$.
Then we obtain the solution to the Lagrange multiplier, $\lambda=n^{-1}(n_0+n_1\pi)$. After profiling out $\boldsymbol{p}$ and omitting terms independent of $(\pi,\alpha,\eta(\cdot))$,
the empirical log likelihood becomes
\begin{equation}\label{eq:empirical-log-likelihood}
\begin{aligned}
\ell_n(\lambda;\pi,\alpha,\eta(\cdot))&=-\sum_{i=1}^{n}\log\left[1+\lambda\{\omega_{\alpha,\eta}(x_i)-1\}\right]+\sum_{i=1}^{n_0}\log\omega_{\alpha,\eta}(x_i)\\
&\quad+\sum_{i=n_0+1}^{n}\log\{\pi\omega_{\alpha,\eta}(x_i)+1-\pi\}.
\end{aligned}
\end{equation}

Let $\rho=n_0/n_1$ and define $\tau(\pi)=\log\{(1-\pi)/\pi\}$. Substituting the expression for $\lambda=n^{-1}(n_0+n_1\pi)$ gives the profile log likelihood
\begin{equation}\label{eq:profile-log-likelihood}
\begin{aligned}
\ell_n(\pi,\alpha,\eta(\cdot))&=\sum_{i=1}^{n_0}\log\left[\frac{\rho\exp\{\alpha+\eta(x_i)-\tau(\pi)\}}{\pi+(\rho+\pi)\exp\{\alpha+\eta(x_i)-\tau(\pi)\}}\right]\\
&\quad+\sum_{i=n_0+1}^{n}\log\left[\frac{\pi+\pi\exp\{\alpha+\eta(x_i)-\tau(\pi)\}}{\pi+(\rho+\pi)\exp\{\alpha+\eta(x_i)-\tau(\pi)\}}\right].
\end{aligned}
\end{equation}
If we choose to parameterize the observed likelihood \eqref{eq:obs-lik} in terms of $\pi, \omega_{\alpha, \eta}(x)$ and $g(x)$, we obtain the same profile log likelihood as in \eqref{eq:profile-log-likelihood}.
For fixed constants $\underline{\pi}\in(0,1/2)$ and $M_\alpha<\infty$, define the parameter space
\begin{align*}
\Theta_n=\left\{(\pi,\alpha,\eta(\cdot)):\pi\in[\underline{\pi},1-\underline{\pi}],\ |\alpha|\leq M_\alpha,\ \eta(\cdot)\in\mathcal{F}_n^0\right\}.
\end{align*}
The profile likelihood estimator is defined as
\begin{equation}\label{eq:estimator}
\begin{aligned}
(\widehat{\pi}_n,\widehat{\alpha}_n,\widehat{\eta}_n(\cdot))\in\underset{(\pi,\alpha,\eta(\cdot))\in\Theta_n}{\arg\max}\ \ell_n(\pi,\alpha,\eta(\cdot)).
\end{aligned}
\end{equation}
\section{An EM-type Algorithm}
\label{sec:em_algorithm}

Empirical likelihood profiling reduces the number of components that need to be estimated, but direct maximization of the resulting criterion (\ref{eq:empirical-log-likelihood}) remains challenging.
In (\ref{eq:empirical-log-likelihood}), each unlabeled observation contributes $\log\{\pi\omega_{\alpha,\eta}(x_i)+1-\pi\}$ to the log likelihood. This term depends jointly on the mixture proportion $\pi$ and the density ratio $\omega_{\alpha,\eta}(x_i)$.
 Moreover, the neural network representation of $\eta(\cdot)$ leads to a nonconcave optimization problem, while the unknown block partition involves a discrete search. The latter two factors render this optimization problem considerably more challenging than that in \cite{sang2025additive}.
Conditional on their posterior probabilities, the update of $\pi$ separates from the density ratio update, and the latter takes the form of a binary regression with fractional responses taking values in $(0, 1)$. We therefore adopt a generalized EM algorithm, allowing approximate optimization of the network parameters and block partition in the M-step to update the density ratio estimate in the binary regression.

\subsection{Complete Data Formulation and E-Step}

For each unlabeled observation $i=n_0+1,\ldots,n$, let $Y_i\in\{0,1\}$ denote its missing class label, with $Y_i=1$ for the positive class and $Y_i=0$ for the negative class. For labeled observations, set $Y_i=1$ for $i=1,\ldots,n_0$. Using the empirical masses $\boldsymbol{p}\in\mathcal{C}_n(\alpha,\eta(\cdot))$ defined in (\ref{eq:restrict-class}), the corresponding complete empirical log likelihood can be written as
\begin{align*}
\ell_n^{\mathrm{c}}(\pi,\alpha,\eta(\cdot),\boldsymbol{p};\boldsymbol{Y})
={}&\sum_{i=1}^{n}\log p_i
+\sum_{i=1}^{n}Y_i\{\alpha+\eta(x_i)\}\\
&+\sum_{i=n_0+1}^{n}\left[Y_i\log\pi+(1-Y_i)\log(1-\pi)\right].
\end{align*}

Let $(\pi^{(r)},\alpha^{(r)},\eta^{(r)}(\cdot))$ denote the parameter values after the $r$th iteration. In the E-step, the posterior probability that an unlabeled observation belongs to the positive class is
\begin{align*}
y_i^{(r+1)}
&=\Pr\bigl\{Y_i=1\mid X_i=x_i;\pi^{(r)},\alpha^{(r)},\eta^{(r)}(\cdot)\bigr\}\\
&=\frac{\pi^{(r)}\exp\{\alpha^{(r)}+\eta^{(r)}(x_i)\}}{\pi^{(r)}\exp\{\alpha^{(r)}+\eta^{(r)}(x_i)\}+1-\pi^{(r)}},
\qquad i=n_0+1,\ldots,n.
\end{align*}
For the labeled observations, set $y_i^{(r+1)}=1$, $i=1,\ldots,n_0$. Taking the conditional expectation of the complete empirical log likelihood gives
\begin{align*}
Q_n^{(r+1)}(\pi,\alpha,\eta(\cdot),\boldsymbol{p})
=Q_{1n}^{(r+1)}(\alpha,\eta(\cdot),\boldsymbol{p})+Q_{2n}^{(r+1)}(\pi),
\end{align*}
where
\begin{align*}
Q_{1n}^{(r+1)}(\alpha,\eta(\cdot),\boldsymbol{p})
&=\sum_{i=1}^{n}\log p_i+\sum_{i=1}^{n}y_i^{(r+1)}\{\alpha+\eta(x_i)\},\\
Q_{2n}^{(r+1)}(\pi)
&=\sum_{i=n_0+1}^{n}\left[y_i^{(r+1)}\log\pi+\{1-y_i^{(r+1)}\}\log(1-\pi)\right].
\end{align*}
Since the conditional expected log likelihood decomposes into two separate components,  $(\alpha,\eta(\cdot),\boldsymbol{p})$ and $\pi$ can be optimized independently. The respective updates are derived in the M-step below.

\subsection{M-Step}\label{subsec:M-step}

The mixture proportion $\pi$ is updated by maximizing $Q_{2n}^{(r+1)}(\pi)$ over the constrained parameter space:
\begin{align*}
\pi^{(r+1)}
=
\underset{\pi\in[\underline{\pi},1-\underline{\pi}]}{\operatorname{argmax}}
\ Q_{2n}^{(r+1)}(\pi)
=
\Pi_{[\underline{\pi},1-\underline{\pi}]}
\left\{
\frac{1}{n_1}
\sum_{i=n_0+1}^{n}
y_i^{(r+1)}
\right\},
\end{align*}
where $\Pi_{\mathcal A}$ denotes projection onto the set $\mathcal A$. When the unconstrained maximizer lies in the interior of the parameter space, this reduces to $\pi^{(r+1)}=n_1^{-1}\sum_{i=n_0+1}^{n}y_i^{(r+1)}$.

We next profile $\boldsymbol{p}$ out of $Q_{1n}^{(r+1)}(\cdot)$. For fixed $(\alpha,\eta(\cdot))$, the optimal probability masses take the form
\begin{align*}
p_i(\alpha,\eta(\cdot))
&=
\frac{1}{n}
[
1+\lambda\{\omega_{\alpha,\eta}(x_i)-1\}
]^{-1},
\qquad i=1,\ldots,n,
\end{align*}
where $\lambda$ is determined by
$\sum_{i=1}^{n} \{\omega_{\alpha,\eta}(x_i)-1\}/[1+\lambda\{\omega_{\alpha,\eta}(x_i)-1\}]=0$.
After profiling out $\boldsymbol{p}$, the conditional objective for $(\alpha,\eta(\cdot))$, up to an additive constant, becomes
\begin{align*}
\overline Q_{1n}^{(r+1)}(\alpha,\eta(\cdot))
=
-\sum_{i=1}^{n}
\log[
1+\lambda\{\omega_{\alpha,\eta}(x_i)-1\}
]
+
\sum_{i=1}^{n}
y_i^{(r+1)}
\{\alpha+\eta(x_i)\}.
\end{align*}

At an interior maximizer, the first order condition with respect to $\alpha$ gives $\lambda^{(r+1)}=\{n_0+\sum_{i=n_0+1}^{n}y_i^{(r+1)}\}/n$. Under the interior update of $\pi$, this can be written as $\lambda^{(r+1)}=(n_0+n_1\pi^{(r+1)})/n$. Let $c^{(r+1)}=\log\{\rho+\pi^{(r+1)}\}-\log\{1-\pi^{(r+1)}\}$ and define $\alpha^\ast=\alpha+c^{(r+1)}$. The M-step for $(\alpha,\eta(\cdot))$ is then equivalent to maximizing
\begin{equation}\label{eq:m_function}
\begin{aligned}
\mathcal M_n^{(r+1)}(\alpha^\ast,\eta(\cdot))
=
\sum_{i=1}^{n}
[
y_i^{(r+1)}
\{\alpha^\ast+\eta(x_i)\}
-
\log\{
1+\exp\{\alpha^\ast+\eta(x_i)\}
\}
],
\end{aligned}
\end{equation}
subject to $(\alpha^\ast-c^{(r+1)},\eta(\cdot))\in\Theta_n$. The negative of this objective is the binary cross entropy loss with fractional responses $y_i^{(r+1)}$, so the continuous network parameters can be updated using standard gradient based optimization methods.

We now incorporate the block structured neural network class
$\mF_n^0$ defined in (\ref{eq:function-class}).
For each $z\in\mathcal Z_p$ defined in (\ref{eq:zp}), let $\mF_{n,z}^0$ denote
the subset of $\mF_n^0$ consisting of functions that admit
a representation under partition $z$.
Thus, $z$ indexes the block structure of $\eta(\cdot)$, while
the parameter updates remain expressed in terms of
$(\pi,\alpha,\eta(\cdot))$.
Recall that the shifted intercept in the preceding
M-step objective is $\alpha+c^{(r+1)}$.
For each fixed $z\in\mathcal Z_p$, we obtain
\begin{align*}
(\widetilde{\alpha}_z,\widetilde{\eta}_z(\cdot))
\in
\underset{
\substack{
(\pi^{(r+1)},\alpha,\eta(\cdot))\in\Theta_n\\
\eta(\cdot)\in\mF_{n,z}^0
}
}{
\operatorname{argmax}
}
\mathcal M_n^{(r+1)}
(\alpha+c^{(r+1)},\eta(\cdot)).
\end{align*}
Here, the iteration superscript is suppressed for the
intermediate estimates obtained under each partition.
The partition is then selected by
\begin{align*}
z^{(r+1)}
\in
\underset{z\in\mathcal Z_p}{\operatorname{argmax}}
\mathcal M_n^{(r+1)}
(\widetilde{\alpha}_z+c^{(r+1)},
\widetilde{\eta}_z(\cdot)).
\end{align*}
The resulting updates are
$\alpha^{(r+1)}=\widetilde{\alpha}_{z^{(r+1)}}$
and $\eta^{(r+1)}(\cdot)=\widetilde{\eta}_{z^{(r+1)}}(\cdot)$.
For each unlabeled observation $i$, let $\widehat{y}_i$ denote the posterior probability of $Y_i=1$ evaluated at the final EM estimates. We set $\widehat{Y}_i=1$ if $\widehat{y}_i>0.5$ and $\widehat{Y}_i=0$ otherwise.

Ideally, the M-step fits the block structured
neural network under every admissible partition and
retains the one maximizing (\ref{eq:m_function}). Since normalization $z_1=1$ removes
the labeling ambiguity, the number of admissible
partitions is $|\mathcal Z_p|=2^{p-1}-1$.
Exhaustive enumeration is therefore feasible only
when $p$ is moderate. For larger $p$, we use the
approximate partition search described below.

\subsection{Approximate Partition Optimization for High Dimensions}
\label{subsec:app-search}

When exhaustive enumeration over $\mathcal Z_p$ becomes computationally prohibitive, we employ an approximate partition optimization procedure based on the straight through estimator (STE) \citep{Yin2019}. This procedure is designed solely to improve computational efficiency and does not change the underlying function class or the theoretical properties of the ideal global maximizer. The main idea is to preserve a binary partition when evaluating the neural network, while introducing continuous gate parameters to provide directions for updating the partition.

Let $\theta=(\theta_1,\theta_2)$ denote the parameters of the two subnetworks, and let $\gamma = (\gamma_1, \ldots, \gamma_p)^{\top} \in\mathbb R^p$ denote the gate parameters. For a temperature $T>0$, define $u_j=\operatorname{expit}(\gamma_j/T)$, where $\operatorname{expit}(t)=1/\{1+\exp(-t)\}$. We introduce the threshold function $H_\tau(t)=\mathbb I\{t\geq\tau\}$ and determine the binary partition by $z_j=H_{1/2}(u_j)$ for $j=2,\ldots,p$. We set $u_1=z_1=1$ to fix the labeling of the two blocks. If all coordinates are assigned to the first block, the free coordinate with the smallest gate value is assigned to the second block, ensuring that $z\in\mathcal Z_p$.

We now describe how the partition is updated within an M step. The conditional expectations from the E step are held fixed throughout this optimization. Let $k$ index the neural network optimization steps within the M step that updates the $r$th EM iterate to the $(r+1)$th. In particular, $k$ is distinct from the EM iteration index $r$ and is reset to zero at the beginning of each M step, with $z(0)=z^{(r)}$. At step $k$, the current binary partition $z(k)$ assigns the covariates to the two subnetworks, and the network function is evaluated as
\begin{align*}
\eta_{\theta,z(k)}(x)
=
\eta_{1,\theta_1}(z(k)\odot x)
+
\eta_{2,\theta_2}((\mathbf 1_p-z(k))\odot x).
\end{align*}
Here, $\theta$ denotes the current subnetwork parameters, with the internal optimization index suppressed for simplicity.

To update the partition, we need gradients with respect to the gate parameters to apply the gradient descent method. However, the threshold function has zero derivative almost everywhere. We therefore use the STE construction $\widetilde z(k)=u(k)+\operatorname{sg}(z(k)-u(k))$, where $\operatorname{sg}(\cdot)$ denotes the stop gradient operator.  For any input $v$, it returns the value $v$, but its derivative is set to zero during gradient computation. Consequently, $\widetilde z(k)=z(k)$ when evaluating the network, whereas gradients are computed through the continuous gate $u(k)$.

Using these surrogate gradients, we jointly update the subnetwork parameters, the intercept, and the gate parameters to approximately maximize $\mathcal M_n^{(r+1)}(\alpha+c^{(r+1)},\eta(\cdot))$ in (\ref{eq:m_function}). Once the gate parameters have been updated to $\gamma(k+1)$, the binary partition is recalculated as $z_j(k+1)=H_{1/2}\{\operatorname{expit}(\gamma_j(k+1)/T)\}$ for $j=2,\ldots,p$, with the same admissibility adjustment as above. The next network evaluation then uses the updated partition $z(k+1)$ rather than $z(k)$. Thus, whenever a gate value crosses the threshold, the corresponding covariate changes its block assignment. This process is repeated, allowing the partition and the two subnetworks to be optimized jointly without enumerating $\mathcal Z_p$.

After the internal optimization, the resulting network and partition form a candidate M step update. Since the STE uses surrogate gradients, this candidate is not guaranteed to increase the original conditional objective. We therefore accept the candidate $(\alpha^{\mathrm{cand}},\eta^{\mathrm{cand}}(\cdot))$ only if
\begin{align}
\overline Q_{1n}^{(r+1)}
(\alpha^{\mathrm{cand}},\eta^{\mathrm{cand}}(\cdot))
\geq
\overline Q_{1n}^{(r+1)}
(\alpha^{(r)},\eta^{(r)}(\cdot))
-
\epsilon_{\mathrm{num}},
\label{eq:ste-acceptance}
\end{align}
where $\epsilon_{\mathrm{num}}$ denotes a nonnegative threshold.
Both sides are evaluated using the same conditional expectations from the E step. If \eqref{eq:ste-acceptance} is satisfied, the candidate is retained; otherwise, the previous network parameters and partition are restored. The update of $\pi$ is handled separately through its conditional objective $Q_{2n}^{(r+1)}(\pi)$.

The acceptance rule is applied only after the internal optimization, so intermediate partition changes need not increase the objective individually. When $\epsilon_{\mathrm{num}}=0$, the completed M step satisfies the generalized EM ascent condition. To account for nonconvexity, we use multiple initializations and retain the solution with the largest observed profile log likelihood.
\subsection{Monotonicity and Convergence Criterion}

The preceding procedure allows the partition and network parameters to change jointly within each M step. Since the STE uses surrogate gradients, the conditional objective may decrease during the internal optimization. However, the acceptance rule in (\ref{eq:ste-acceptance}) ensures that the completed M step satisfies the required ascent condition when $\epsilon_{\mathrm{num}}=0$. Thus, monotonicity is imposed on the accepted EM updates, rather than on the intermediate gradient updates. The following proposition formalizes the resulting ascent property of the observed profile log likelihood.

\begin{proposition}[Monotonicity of the EM algorithm]
\label{pro:em}
Let $(\pi^{(r)},\alpha^{(r)},\eta^{(r)}(\cdot))$ denote the parameter values after iteration $r$.
Suppose that
\begin{align*}
\overline Q_{1n}^{(r+1)}
(\alpha^{(r+1)},\eta^{(r+1)}(\cdot))
\geq
\overline Q_{1n}^{(r+1)}
(\alpha^{(r)},\eta^{(r)}(\cdot))
-
\epsilon_{\mathrm{num}}.
\end{align*}
Then the observed profile log likelihood satisfies
\begin{align*}
\ell_n(\pi^{(r+1)},\alpha^{(r+1)},\eta^{(r+1)}(\cdot))
\geq
\ell_n(\pi^{(r)},\alpha^{(r)},\eta^{(r)}(\cdot))
-
\epsilon_{\mathrm{num}}.
\end{align*}
In particular, when $\epsilon_{\mathrm{num}}=0$, the sequence of observed profile log likelihood values is nondecreasing.
\end{proposition}

The result follows from the standard EM ascent argument. The update of $\pi$ increases its conditional objective, while the acceptance rule ensures that the completed update of $(\alpha,\eta(\cdot))$ satisfies the required ascent condition. Together, these conditions yield the stated inequality for the observed profile log likelihood.

The important distinction is that the intermediate STE updates are not required to increase the conditional objective. Within the optimization, the partition may change repeatedly, and some of these changes may reduce the objective. Monotonicity follows from evaluating the original profiled conditional objective after the optimization and rejecting the completed proposal if the acceptance condition is not satisfied. Hence, when $\epsilon_{\mathrm{num}}=0$, the procedure constitutes a generalized EM algorithm without requiring global optimization of the network or partition at each iteration.

The iterations are terminated when the relative change in the observed profile log likelihood satisfies
$\Delta_r=|\ell_n^{(r+1)}-\ell_n^{(r)}|/(1+|\ell_n^{(r)}|)\leq\varepsilon$,
where $\ell_n^{(r)}=\ell_n(\pi^{(r)},\alpha^{(r)},\eta^{(r)}(\cdot))$ and $\varepsilon>0$ is a prescribed convergence tolerance. A maximum number of EM iterations is also imposed.

When $\epsilon_{\mathrm{num}}=0$, Proposition~\ref{pro:em} implies that the observed profile log likelihood is nondecreasing. If it is bounded above, the sequence of likelihood values therefore converges. This conclusion concerns the objective values only. Because the optimization problem is nonconvex, convergence of the likelihood values does not imply convergence of the network parameters or recovery of a global maximizer.

When $\epsilon_{\mathrm{num}}>0$, exact monotonicity is replaced by the approximate ascent bound in Proposition~\ref{pro:em}. A small positive tolerance may be used to accommodate the numerical optimization error. If iteration dependent tolerances $\epsilon_{\mathrm{num},r}$ are used, summability of these tolerances, together with boundedness of the likelihood values, ensures convergence of the likelihood sequence.
\section{Theoretical Results}
\label{sec:theory}

We now establish the asymptotic properties of the proposed neural network
profile likelihood estimator defined in (\ref{eq:estimator}). We first impose the following regularity conditions.

\begin{assumption}\label{ass:basic}
There exist constants $M<\infty$, $\underline{\pi}\in(0,1/2)$, and
$C_0>0$ such that
$|\alpha_0|\leq M$, $\pi_0\in[\underline{\pi},1-\underline{\pi}]$, and $C_0^{-1}\leq h_0(x)\leq C_0$ for $x$ in the support of $X$. We further assume that
$n_0/n_1\rightarrow r\in(0,\infty)$.
\end{assumption}

Assumption~\ref{ass:basic} imposes standard boundedness and interiority
conditions. The restriction on $\pi_0$ rules out boundary mixture
proportions, while the bounds on $h_0(\cdot)$ prevent degeneracy of the
reference density. Together with the H\"older regularity in
Assumption~\ref{ass:hierarchical-smoothness}, these conditions facilitate
control of the profile likelihood. Related conditions are standard in
sieve based semiparametric estimation
\citep{chen2007large}.

\begin{theorem}[Consistency]
\label{thm:consistency}
Suppose Assumptions~\ref{ass:block-model}, \ref{ass:hierarchical-smoothness}, and \ref{ass:basic} hold,
and the population profile likelihood is uniquely maximized at
$(\pi_0,\alpha_0,\eta_0(\cdot))$. Let $\mathcal{F}_n^0$
satisfy
\[
\mD\lesssim L\log L,\qquad
\mW\lesssim N\log N,\qquad\text{and}~~
\mS\lesssim LN^2\log L(\log N)^2
\]
for some integers $L, N \geq 3$.
If \(LN\to\infty\) and \((p+\mS\mD\log\mS\log n)/n\to0\), then \(\widehat{\pi}_n\xrightarrow{p}\pi_0\), \(\widehat{\alpha}_n\xrightarrow{p}\alpha_0\), and \(\|\widehat{\eta}_n(\cdot)-\eta_0(\cdot)\|_{L_2(P_X)}\xrightarrow{p}0\).
\end{theorem}
Theorem~\ref{thm:consistency} establishes joint consistency of the mixture
proportion $\pi_0$, the intercept $\alpha_0$, and the aggregate density ratio component $\eta_0(\cdot)$,
without requiring recovery of the underlying block partition. As indicated in Lemma \ref{lem:approximation}, the condition
$LN\to\infty$ allows the sieve approximation error to vanish, whereas
$(p+\mS\mD\log \mS\log n)/n\to0$ controls its stochastic complexity. In
particular, the dimension term $p$ reflects the additional cost of searching over
an unknown partition.

We next give the convergence rate of the proposed estimators.

\begin{theorem}[Convergence rate]
\label{thm:rate}
Under the conditions of Theorem~\ref{thm:consistency},
\[
|\widehat{\pi}_n-\pi_0|^2
+
|\widehat{\alpha}_n-\alpha_0|^2
+
\|\widehat{\eta}_n(\cdot)-\eta_0(\cdot)\|_{L_2(P_X)}^2
=
O_p\left(
(LN)^{-4\gamma_0}
+
\frac{p+\mS\mD\log \mS\log n}{n}
\right).
\]
Equivalently, up to logarithmic factors,
\[
|\widehat{\pi}_n-\pi_0|^2
+
|\widehat{\alpha}_n-\alpha_0|^2
+
\|\widehat{\eta}_n(\cdot)-\eta_0(\cdot)\|_{L_2(P_X)}^2
=
\widetilde O_p\left(
(LN)^{-4\gamma_0}
+
\frac{p+L^2N^2}{n}
\right).
\]
\end{theorem}

Theorem~\ref{thm:rate} separates approximation error from stochastic
error. By Lemma~\ref{lem:approximation}, the block ReLU sieve approximates
$\eta_0(\cdot)$ with an error of order at most $(LN)^{-2\gamma_0}$ in terms of the $\|\cdot\|_{\infty}$ norm,
yielding the squared approximation term $(LN)^{-4\gamma_0}$.
The remaining term reflects the complexity of the network and the
additional uncertainty from the unknown partition. In particular,
$\gamma_0$ is the smallest of the block
smoothness to dimension ratios $h_b/|S_b|$ and the ambient dimension
$p$ enters through the stochastic complexity term. Related
structure adaptive approximation results can be found in \cite{yan2025deep} and \cite{kohler2021rate}.

Establishing asymptotic normality of \(\widehat\pi_n\) requires considering the least favorable direction for \(\pi\) in \(\eta(\cdot)\) \citep{murphy2000profile}. This direction often lies outside the sieve. Smoothness assumptions on this direction are commonly used to ensure that it can be well approximated by functions in the sieve \citep{ding2011sieve,yan2025semiparametric}. In our setting, the block structure makes the function class nonconvex. Even when the approximation is accurate, a small step along the approximating direction may take a candidate function outside the sieve. We therefore impose the following condition on local likelihood comparisons within the sieve.

Write \(\theta=(\pi,\alpha,\eta(\cdot))\) and \(\theta_0=(\pi_0,\alpha_0,\eta_0(\cdot))\). Let \(Z\) indicate whether an observation belongs to the labeled group. Under the pooled distribution, \(P(Z=1)=n_0/n\), and the conditional densities of \(X\) given \(Z=1\) and \(Z=0\) are \(g_0(\cdot)\) and \(q_0(\cdot)\), respectively. Define
\[
s_{\theta,n}(x)=\frac{\rho\exp\{\alpha+\eta(x)\}}{1-\pi+(\rho+\pi)\exp\{\alpha+\eta(x)\}},
\quad
m_n(\theta)=Z\log s_{\theta,n}(X)+(1-Z)\log\{1-s_{\theta,n}(X)\},
\]
where \(\rho=n_0/n_1\). Thus \(\ell_n(\theta)=nE_n m_n(\theta)\), where \(E_n\) denotes the sample average. In particular,
\[
s_{0,n}(x):=s_{\theta_0,n}(x)=\frac{n_0g_0(x)}{n_0g_0(x)+n_1q_0(x)}=P(Z=1\mid X=x).
\]
Let \(r_n=(L_nN_n)^{-2\gamma_0}+\{(p+\mS_n\mD_n\log \mS_n\log n)/n\}^{1/2}\) denote the deterministic rate in Theorem~\ref{thm:rate}.

\begin{assumption}[Local likelihood comparisons]\label{ass:alt-pi-comparison}
There exists a sequence of deterministic functions \(v_n\) with \(\sup_n\|v_n\|_\infty<\infty\) such that the following holds. Define
\[
\psi_n(X,Z)=\{Z-s_{0,n}(X)\}v_n(X),\qquad J_n=E(\psi_n^2).
\]
For every fixed \(C>0\), there exists a constant \(M_C<\infty\) such that, for all sufficiently large \(n\), every \(\theta\in\Theta_n\) satisfying
$|\pi-\pi_0|+|\alpha-\alpha_0|+\|\eta-\eta_0\|_{L_2(P_X)}\le Cr_n$
admits, for each \(b\in\{-1,1\}\), a feasible \(\theta_b=(\pi+b/n,\alpha_b,\eta_b)\in\Theta_n\) such that the likelihood increment \(D_b=n\{m_n(\theta_b)-m_n(\theta)\}\) satisfies
\[
E D_b\ge -bJ_n(\pi-\pi_0)-M_Cr_n^2,\qquad
\|D_b-b\psi_n\|_2\le M_Cr_n,\qquad
\|D_b\|_\infty\le M_C.
\]
\end{assumption}

Assumption~\ref{ass:alt-pi-comparison} replaces differentiation along a least favorable path with two feasible likelihood comparisons. Near the truth, an increase or decrease of \(1/n\) in \(\pi\) can be accompanied by an adjustment to the intercept \(\alpha\) and the block function \(\eta(\cdot)\) within the original parameter space. The adjustments may differ, but the scaled log likelihood increments must agree to first order with \(\psi_n\) for an increase and with \(-\psi_n\) for a decrease. At the maximizer, neither move can increase the sample log likelihood. These two inequalities yield an approximate score equation for \(\pi\).

The following theorem gives the limiting distribution of the likelihood estimator of \(\pi_0\).

\begin{theorem}[Asymptotic normality of the mixture proportion]\label{thm:asymptotic}
Suppose the conditions of Theorem~\ref{thm:rate} hold.  Suppose \(\gamma_0>1/2\), and let \(L=L_n\) and \(N=N_n\) satisfy
\[
L_nN_n\asymp n^\kappa(\log n)^{-4},\qquad \frac{1}{8\gamma_0}<\kappa<\frac14.
\]
If Assumption~\ref{ass:alt-pi-comparison} holds, \(J_n\to J>0\), and
\[
\Omega=\lim_{n\to\infty}\left\{\frac{n_0}{n}\operatorname{Var}(\psi_n\mid Z=1)+\frac{n_1}{n}\operatorname{Var}(\psi_n\mid Z=0)\right\}\in(0,\infty),
\]
then the likelihood maximizer satisfies
$
\sqrt n(\widehat\pi_n-\pi_0)\xrightarrow{d}N(0,\Omega/J^2).
$
\end{theorem}

In Theorem~\ref{thm:asymptotic}, the lower bound on \(\kappa\) controls the network approximation error, while the upper bound controls the stochastic error from fitting the network. Together they give \(\sqrt n\,r_n^2\to0\), so the second-order error in the likelihood comparisons is negligible at the scale of inference for \(\pi_0\).

\section{Numerical Studies}\label{sec:simulation}

In this section, we use three simulation settings to assess estimation of the mixture proportion $\pi_0$ and the log density ratio component $\eta_0(x)$, classification of unlabeled observations, and coverage of confidence intervals for $\pi_0$.
Then we revisit the two motivating examples from the Introduction. We estimate the prevalence of undeclared work among respondents who did not report it and the proportion of background locations where the Swiss tree species occurs.

\subsection{Simulation design}

We consider three data generating settings to evaluate the proposed method under varying degrees of nonlinearity, interaction, and dimensionality. Throughout, the true mixture proportion is fixed at $\pi_0=0.4$.
For each Monte Carlo replication, let $n_0$ and $n_1$ denote the numbers of labeled and unlabeled observations, respectively, with $n=n_0+n_1$. We first draw $n^*\sim\operatorname{Binomial}(n_1,\pi_0)$, representing the number of positive observations in the unlabeled sample. Candidate observations are generated independently according to
$
X\sim U([0,1]^p),$ $Y\mid X=x\sim\operatorname{Bernoulli}\{\operatorname{expit}(m(x))\}.
$
Sampling continues until $n_0+n^*$ positive observations and $n_1-n^*$ negative observations have been obtained. The labeled sample comprises $n_0$ positive observations, while the remaining $n^*$ positives and $n_1-n^*$ negatives form the unlabeled sample.
Let $g(x)$ and $h(x)$ denote the class-conditional densities of $X$ given $Y=1$ and $Y=0$, respectively. By Bayes' rule, $\log\{g(x)/h(x)\}=m(x)+C$, where $C$ is independent of $x$. Thus, the choice of $m(x)$ determines the nonconstant component of the log density ratio, with additive constants absorbed into the intercept.

We consider the following three settings with different $m(x)$:
\begin{enumerate}[label=Setting~\arabic*., leftmargin=*]
\item An additive quadratic function ($p=5$):
\[
m_1(x)=c_1+10\sum_{j=1}^{5}x_j^2.
\]
\item A nonlinear function with block interactions ($p=5$):
\[
m_2(x)=c_2+7\sin\{1.1\pi(x_1+x_2)\}+5.2\exp(x_3x_4)+2(x_5-0.5).
\]
\item A high dimensional block function ($p=20$):
\[
m_3(x)=c_3+\sum_{b=1}^{10}a_b\left\{H_b(x)+0.6H_b^2(x)\right\}.
\]
\end{enumerate}

Setting 1 is an additive quadratic model without covariate interactions. Setting 2 introduces nonlinear interactions within two bivariate blocks, $\{1,2\}$ and $\{3,4\}$, together with a univariate linear effect on $x_5$. Setting 3 considers 20 covariates partitioned into 10 disjoint blocks, with the $b$th block comprising $(x_{2b-1},x_{2b})$. Within each block, the signal is constructed from the capped transformation $H_b(x)=\operatorname{clip}\{4(x_{2b-1}+x_{2b}-1),-1,1\}$, where $\operatorname{clip}(t,-1,1)=\max\{-1,\min(t,1)\}$. The block coefficients are specified as $\boldsymbol{a}=(a_1,\ldots,a_{10})^\top=(4.8,1.9,0.8,0.3,0.2,\ldots,0.2)^\top$, with the final six entries equal to $0.2$. The unequal coefficients generate heterogeneous signal strengths across blocks, while the capped quadratic transformation introduces nonlinear dependence within each block. The constants $c_1$, $c_2$, and $c_3$ are chosen so that $\mathbb{E}\{m_1(X)\}=5$, $\mathbb{E}\{m_2(X)\}=0$, and $\mathbb{E}\{m_3(X)\}=-0.8$, respectively, under the uniform design.

For Settings 1 and 2, we consider total sample sizes $n\in\{3000,7500,12000\}$, whereas for Setting 3 we set $n\in\{6000,12000,18000\}$. In all settings, we allocate $n_0=5n/6$ observations to the labeled sample and $n_1=n-n_0$ to the unlabeled sample. The convergence tolerance for the iterative estimation procedure is set to $10^{-5}$.

\subsection{Implementation and bootstrap inference}
\label{subsec:bootstrap}
The nonparametric component $\eta_0(x)$ is approximated by the block ReLU neural network described in Section~\ref{subsec:NN}. Each of the two subnetworks is fully connected, with two hidden layers of width 32 for Settings 1 and 2, and three hidden layers of width 16 for Setting 3. The network parameters are updated in the M-step by minimizing the binary cross-entropy objective using the Adam optimizer with an initial learning rate of $10^{-3}$.
To account for the nonconvexity of the optimization problem, we use 20 independent random initializations and retain the solution with the largest observed profile log likelihood. In all three settings, the unknown partition is estimated using the STE partition search described in Section~\ref{subsec:app-search}, rather than exhaustive enumeration.

For inference on the mixture proportion $\pi_0$, we employ a stratified nonparametric bootstrap that preserves the positive and unlabeled sampling structure, since the asymptotic variance of the mixture proportion estimator is difficult to compute directly. The labeled and unlabeled samples are resampled independently, with their respective sample sizes held fixed. For each bootstrap sample, the estimation procedure, including the partition search, is repeated to obtain $\widehat{\pi}_r^*$, $r=1,\ldots,R$.
We construct a 95\% confidence interval using a normal approximation on the logit scale. Let $\widehat{\xi}=\operatorname{logit}(\widehat{\pi})$ and $\widehat{\xi}_r^*=\operatorname{logit}(\widehat{\pi}_r^*)$, and define the bootstrap standard error by
\[
\widehat{\mathrm{se}}_{\xi}^*
=\left\{\frac{1}{R-1}\sum_{r=1}^{R}(\widehat{\xi}_r^*-\overline{\xi}^*)^2\right\}^{1/2},
\qquad
\overline{\xi}^*=\frac{1}{R}\sum_{r=1}^{R}\widehat{\xi}_r^*.
\]
The resulting confidence interval for $\pi_0$ is
$
\left[
\operatorname{expit}\{\widehat{\xi}-z_{0.975}\widehat{\mathrm{se}}_{\xi}^*\},
\operatorname{expit}\{\widehat{\xi}+z_{0.975}\widehat{\mathrm{se}}_{\xi}^*\}
\right],
$
where $z_{0.975}$ is the 97.5th percentile of the standard normal distribution. Working on the logit scale ensures that the interval lies within $(0,1)$ and allows asymmetric confidence limits after back-transformation.

\subsection{Simulation results}

We compare the proposed method (Proposed) with the linear
exponential model (Linear) and the generalized additive exponential model of \citet{sang2025additive} (GAET).
Each setting is repeated independently $R=200$ replications.
We evaluate estimation of the mixture proportion $\pi_0$
using the empirical bias, standard error (SE), and root
mean squared error (RMSE). For the evaluation of  nonparametric component
$\eta_0(x)$, we consider the normalized mean absolute error
(NRMAE), defined as
$\mathrm{NRMAE}=\{n^{-1}\sum_{i=1}^{n}|\widehat{\eta}(X_i)-\eta_0(X_i)|\}/(Q_{0.975}-Q_{0.025})$,
where $Q_{\tau}$ is the true
$\tau$-quantile of $\eta_0(X)$.
For each unlabeled observation $i$, we predict the class label by $\widehat{Y}_i=\mathbf{1}\{\widehat{y}_i>0.5\}$, where the estimated posterior probability of membership in the positive class is
\begin{equation}\label{eq:classification}
\begin{aligned}
\widehat{y}_i=\frac{\widehat{\pi}\exp\{\widehat{\alpha}+\widehat{\eta}(x_i)\}}{\widehat{\pi}\exp\{\widehat{\alpha}+\widehat{\eta}(x_i)\}+1-\widehat{\pi}},\quad i=n_0+1,\ldots,n.
\end{aligned}
\end{equation}
The false positive rate (FP), false negative rate (FN), and overall classification error rate (Err) are defined as
\[
\mathrm{FP}
=\frac{\#\{i:Y_i=0,\widehat{Y}_i=1\}}
{\#\{i:Y_i=0\}},\quad
\mathrm{FN}
=\frac{\#\{i:Y_i=1,\widehat{Y}_i=0\}}
{\#\{i:Y_i=1\}},\quad
\mathrm{Err}
=\frac{\#\{i:Y_i\neq\widehat{Y}_i\}}{n_1}.
\]
We report $\Delta\mathrm{FP}$, $\Delta\mathrm{FN}$, and $\Delta\mathrm{Err}$ by subtracting the corresponding Bayes error rates from those of each fitted classifier. The Bayes classifier is obtained by replacing the estimates in (\ref{eq:classification}) with their true values $\pi_0$, $\alpha_0$, and $\eta_0(\cdot)$.

Table~\ref{tab:simulation_performance} summarizes the estimation results for the mixture proportion $\pi_0$ and the nonparametric component $\eta_0(\cdot)$ of the log density ratio, along with $\Delta\mathrm{FP}$, $\Delta\mathrm{FN}$,  $\Delta\mathrm{Err}$ and the Bayes classification error. In Setting 1, where the true log density ratio is additive, GAET performs particularly well, as its model is specifically designed for additive structures. The proposed method also performs well, with a small bias in estimating $\pi_0$ and classification performance close to the Bayes benchmark. At $n=12{,}000$, its bias is $-0.011$, and its $\Delta\mathrm{Err}$ is only 0.004, compared with 0.001 for GAET.
In Settings 2 and 3, which involve nonlinear interactions among covariates, the proposed method clearly outperforms both competing methods in estimation and classification. In Setting 2, at $n=12{,}000$, the proposed method achieves an NRMAE of 0.063, compared with 0.227 for Linear and 0.163 for GAET. Its bias in estimating $\pi_0$ is also substantially smaller, and its $\Delta\mathrm{Err}$ is only 0.004, compared with 0.332 and 0.146 for the two competing methods. Similar improvements are observed in the higher-dimensional Setting 3. At $n=18{,}000$, the proposed method achieves an NRMAE of 0.100, compared with 0.139 for Linear and 0.137 for GAET, while its $\Delta\mathrm{Err}$ is only 0.008, compared with 0.074 and 0.073, respectively. In both settings, the estimation and classification errors decrease as the sample size increases, with classification performance approaching the Bayes benchmark.

\begin{figure}[!htbp]
\centering
\includegraphics[width=\textwidth]{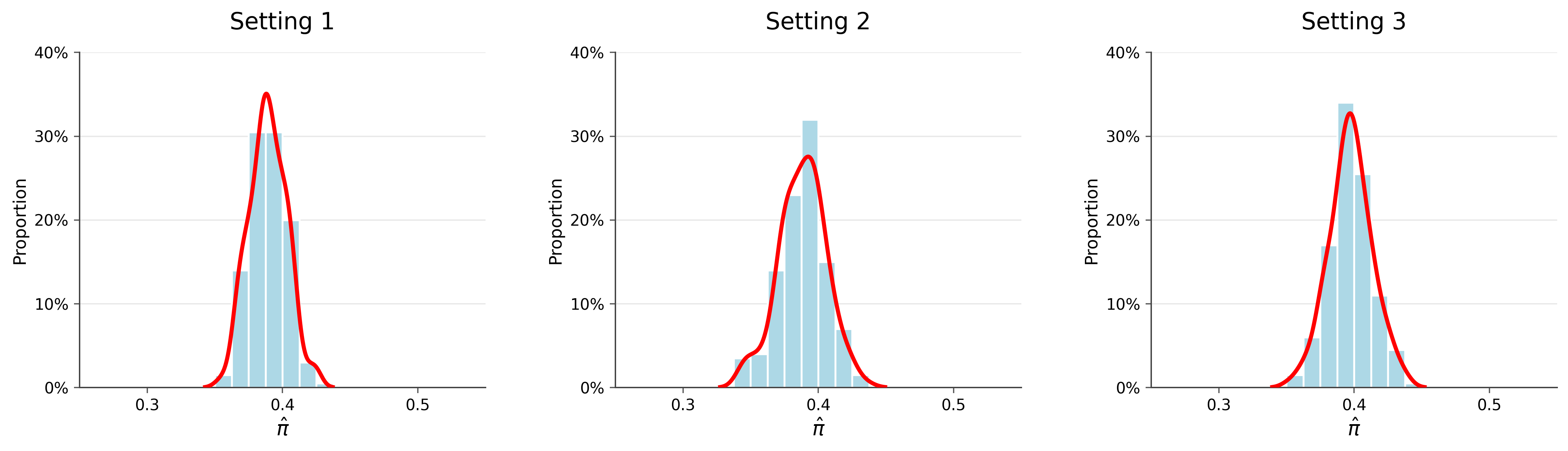}
\caption{Empirical distributions of the estimated mixture proportion $\hat{\pi}$ under three simulation settings, based on 200 Monte Carlo replications. The sample sizes are $n=12{,}000$ for Settings 1 and 2 and $n=18{,}000$ for Setting 3. The histograms display the proportions of estimates within each bin, while the red curves represent kernel density estimates scaled to the same proportion scale.}
\label{fig:pi_histogram}
\end{figure}

Figure~\ref{fig:pi_histogram} shows that the empirical
distributions of $\widehat{\pi}$ are approximately
bell-shaped and concentrated near the true value
$\pi_0=0.4$, consistent with the asymptotic normality
result. Table~\ref{tab:coverage_probability} reports
the empirical coverage probabilities of the nominal
95\% bootstrap confidence intervals. Coverage is
close to the nominal level in Settings 2 and 3,
ranging from 0.950 to 0.965, and improves from
0.860 to 0.930 with increasing sample size in
Setting 1. These findings support the effectiveness
of the proposed bootstrap procedure for inference
on the mixture proportion.

\begin{table}[!htbp]
\centering

\caption{Classification error rate differences ($\Delta\mathrm{FP}$, $\Delta\mathrm{FN}$, and $\Delta\mathrm{Err}$) relative to the Bayes classifier, bias, standard error (SE), and root mean squared error (RMSE) of the estimated mixture proportion, and normalized mean absolute error (NRMAE) of the estimated log density ratio component, based on 200 Monte Carlo replications. The Bayes rows report absolute classification error rates.}
\label{tab:simulation_performance}

\small
\setlength{\tabcolsep}{4pt}
\begin{tabular*}{\linewidth}{@{\extracolsep{\fill}}cc l rrr rrrr@{}}
\toprule
Setting & $n$ & Method & $\Delta$FP & $\Delta$FN & $\Delta$Err & Bias & SE & RMSE & NRMAE \\
\midrule

\multirow{10}{*}{1}
& 3000 & Proposed & $-0.009$ & 0.048 & 0.013 & $-0.025$ & 0.029 & 0.038 & 0.057 \\
& & Linear & 0.013 & 0.059 & 0.031 & $-0.010$ & 0.030 & 0.031 & 0.086 \\
& & GAET & $-0.006$ & 0.020 & 0.004 & $-0.012$ & 0.027 & 0.029 & 0.023 \\

& 7500 & Proposed & $-0.009$ & 0.029 & 0.006 & $-0.019$ & 0.016 & 0.024 & 0.055 \\
& & Linear & 0.008 & 0.053 & 0.026 & $-0.009$ & 0.017 & 0.019 & 0.087 \\
& & GAET & $-0.006$ & 0.014 & 0.002 & $-0.008$ & 0.015 & 0.017 & 0.018 \\

& 12000 & Proposed & $-0.004$ & 0.018 & 0.004 & $-0.011$ & 0.014 & 0.017 & 0.049 \\
& & Linear & 0.011 & 0.052 & 0.028 & $-0.008$ & 0.015 & 0.017 & 0.086 \\
& & GAET & $-0.005$ & 0.011 & 0.001 & $-0.007$ & 0.013 & 0.015 & 0.017 \\
& & Bayes & 0.044 & 0.112 & 0.071 & -- & -- & -- & -- \\

\midrule

\multirow{10}{*}{2}
& 3000 & Proposed & $-0.008$ & 0.058 & 0.019 & $-0.026$ & 0.038 & 0.046 & 0.084 \\
& & Linear & $-0.050$ & 0.896 & 0.328 & $-0.371$ & 0.042 & 0.373 & 0.226 \\
& & GAET & 0.213 & 0.049 & 0.147 & 0.111 & 0.047 & 0.120 & 0.174 \\

& 7500 & Proposed & $-0.007$ & 0.028 & 0.007 & $-0.015$ & 0.022 & 0.026 & 0.064 \\
& & Linear & $-0.050$ & 0.902 & 0.331 & $-0.381$ & 0.023 & 0.382 & 0.226 \\
& & GAET & 0.223 & 0.032 & 0.147 & 0.122 & 0.029 & 0.125 & 0.164 \\

& 12000 & Proposed & $-0.007$ & 0.021 & 0.004 & $-0.012$ & 0.018 & 0.021 & 0.063 \\
& & Linear & $-0.050$ & 0.902 & 0.332 & $-0.384$ & 0.017 & 0.385 & 0.227 \\
& & GAET & 0.223 & 0.030 & 0.146 & 0.123 & 0.022 & 0.125 & 0.163 \\
& & Bayes & 0.050 & 0.098 & 0.069 & -- & -- & -- & -- \\

\midrule

\multirow{10}{*}{3}
& 6000 & Proposed & 0.014 & 0.036 & 0.023 & $-0.006$ & 0.031 & 0.032 & 0.139 \\
& & Linear & $-0.026$ & 0.236 & 0.079 & $-0.095$ & 0.025 & 0.098 & 0.140 \\
& & GAET & $-0.025$ & 0.237 & 0.079 & $-0.094$ & 0.026 & 0.098 & 0.139 \\

& 12000 & Proposed & 0.007 & 0.020 & 0.012 & $-0.002$ & 0.023 & 0.023 & 0.114 \\
& & Linear & $-0.027$ & 0.229 & 0.075 & $-0.091$ & 0.019 & 0.093 & 0.140 \\
& & GAET & $-0.025$ & 0.224 & 0.075 & $-0.089$ & 0.019 & 0.091 & 0.138 \\

& 18000 & Proposed & 0.004 & 0.014 & 0.008 & $-0.003$ & 0.016 & 0.016 & 0.100 \\
& & Linear & $-0.027$ & 0.227 & 0.074 & $-0.092$ & 0.016 & 0.093 & 0.139 \\
& & GAET & $-0.024$ & 0.218 & 0.073 & $-0.087$ & 0.016 & 0.089 & 0.137 \\
& & Bayes & 0.042 & 0.096 & 0.063 & -- & -- & -- & -- \\

\bottomrule
\end{tabular*}

\end{table}

\begin{table}[!htbp]
\centering
\caption{Empirical coverage probabilities of nominal
95\% logit scale standard error confidence intervals
for $\pi_0$ over 200 selected Monte Carlo replications.}
\label{tab:coverage_probability}

\setlength{\tabcolsep}{12pt}
\begin{tabular}{@{}cccc@{}}
\toprule
$n$ & Setting 1 & Setting 2 & Setting 3 \\
\midrule
$n_1$  & 0.860 & 0.965 & 0.960 \\
$n_2$ & 0.890 & 0.965 & 0.960 \\
$n_3$ & 0.930 & 0.950 & 0.955 \\
\bottomrule
\end{tabular}

\end{table}

\FloatBarrier
\subsection{Real data applications}\label{sec:real-data}

We revisit the two applications of \citet{sang2025additive}, using the same definitions of the labeled and unlabeled samples and the same set of covariates in each study. Section~S.3 of the supplementary material describes the detailed covariates selected in each application.

The first application is Special Eurobarometer Survey~402, which asked respondents whether they had undertaken undeclared paid work in the preceding 12 months \citep{arezzo2024}. Respondents who answered affirmatively form the labeled sample. Those who answered negatively or did not answer the question form the unlabeled sample. Restricting the analysis to respondents with complete covariates gives $n_0=1{,}145$ labeled and $n_1=23{,}086$ unlabeled observations. Here $\pi_0$ is the proportion of respondents who engaged in undeclared work among those who did not report doing so.
We choose age, tax morale, gender, occupational status, difficulty paying bills, and perceived risk of detection as covariates. Age and tax morale enter as numerical variables, and the four categorical variables contribute eight binary indicators.

Among respondents who did not report undeclared work, the estimated participation rate is $\widehat{\pi}=0.088$. The 95\% confidence interval from the logit-scale bootstrap procedure in Section~\ref{subsec:bootstrap} is $[0.051,\,0.148]$. The corresponding bootstrap normal approximation interval on the original probability scale is $[0.047,\,0.129]$. Both intervals contain the GAET estimate of $0.082$ and the linear exponential model estimate of $0.097$. For the full analysis sample, the estimated prevalence of undeclared work is $(n_0+n_1\widehat{\pi})/(n_0+n_1)=13.1\%$, compared with $12.5\%$ under GAET, $13.9\%$ under the linear model, and the naive estimate of $4.6\%$ reported by \citet{arezzo2024}. The fitted model assigns age and gender to the same block, allowing the association between age and participation in undeclared work to differ between men and women. For space consideration, Table~S1 in the supplementary material gives the full partition of the ten covariates.

The second application concerns the occurrence of the anonymized Swiss tree species \texttt{swi28} in the species distribution data of \citet{elith2020}. We use all $n_0=5{,}528$ recorded presences of \texttt{swi28} and all $n_1=10{,}000$ randomly sampled background locations in the Swiss data. Species presence is unknown at the background locations, and $\pi_0$ denotes the proportion of these locations at which \texttt{swi28} occurs. We choose 13 environmental predictors, covering vegetation, soil, climate, and topography, and estimate their allocation to the two network blocks.

The estimated proportion of background locations at which \texttt{swi28} occurs is $\widehat{\pi}=0.082$. The 95\% bootstrap confidence intervals are $[0.049,\,0.136]$ on the logit-scale bootstrap procedure in Section~\ref{subsec:bootstrap} and $[0.046,\,0.118]$ using the normal approximation on the original probability scale. The GAET estimate of $0.124$ falls within the first interval and above the upper limit of the second. The linear exponential model estimate of $0.146$ exceeds both upper limits. Table~S2 in the supplementary material gives the full partition of the 13 predictors. From Table~S2, the fitted model assigns mean temperature in the coldest month and the number of days with rainfall exceeding 1~mm to the same block, allowing the association between winter temperature and species occurrence to vary with rainfall frequency.

\section{Conclusion}\label{sec:conclusion}

We proposed a block additive density ratio model for positive and unlabeled data that allows nonlinear interactions among covariates within each block. We showed that the mixture proportion and the log density ratio are identifiable even when the block partition is unknown. We developed a generalized EM algorithm that combines empirical likelihood with a block ReLU network to estimate the mixture proportion $\pi$, the block functions $\eta(x)$, and the partition jointly. We established consistency, convergence rates and asymptotic normality for the estimators. In simulations with nonlinear interactions, the proposed method estimated the mixture proportion more accurately and achieved lower classification error than linear and additive exponential tilting. We applied the method to estimate the prevalence of undeclared work among respondents who did not report it and the proportion of randomly sampled background locations at which a Swiss tree species occurs.

\section*{Disclosure statement}

The authors do not have conflicts of interest to declare.

\section*{Data availability statement}

The undeclared work microdata from Special Eurobarometer Survey~402 are available from the GESIS Data Archive as part of Eurobarometer~79.2 (study ZA5688, version~6.0.0, \url{https://doi.org/10.4232/1.12577}). The Swiss tree species data are available in the \href{https://CRAN.R-project.org/package=disdat}{\texttt{disdat} R package}.
The \texttt{SWI} presence records for \texttt{swi28} and the \texttt{SWI} background sample were used in the analysis.

\section*{Declaration of Generative AI Use}

The authors used OpenAI Codex (GPT-6.2 Astra) primarily to refine the language of the manuscript and improve the readability of the code.

\bibliographystyle{apalike}
\bibliography{ref.bib}

@article{arezzo2024,
  author  = {Arezzo, Maria Felice and Guagnano, Giuseppina and Vitale, Domenico},
  title   = {Estimating the Size of Undeclared Work From Partially Misclassified Survey Data via the Expectation--Maximization Algorithm},
  journal = {Journal of the Royal Statistical Society Series C: Applied Statistics},
  year    = {2024},
  volume  = {73},
  number  = {3},
  pages   = {816--834}
}

@article{blanchard2010novelty,
  author  = {Blanchard, Gilles and Lee, Gyemin and Scott, Clayton},
  title   = {Semi-Supervised Novelty Detection},
  journal = {Journal of Machine Learning Research},
  year    = {2010},
  volume  = {11},
  number  = {99},
  pages   = {2973--3009}
}

@incollection{chen2007large,
  author    = {Chen, Xiaohong},
  title     = {Large Sample Sieve Estimation of Semi-Nonparametric Models},
  booktitle = {Handbook of Econometrics},
  editor    = {Heckman, James J. and Leamer, Edward E.},
  year      = {2007},
  volume    = {6B},
  chapter   = {76},
  publisher = {North-Holland},
  address   = {Amsterdam},
  pages     = {5549--5632}
}

@article{ding2011sieve,
  author  = {Ding, Ying and Nan, Bin},
  title   = {A Sieve {M}-Theorem for Bundled Parameters in Semiparametric Models, With Application to the Efficient Estimation in a Linear Model for Censored Data},
  journal = {The Annals of Statistics},
  year    = {2011},
  volume  = {39},
  number  = {6},
  pages   = {3032--3061}
}

@article{elith2020,
  author  = {Elith, Jane and Graham, Catherine H. and Valavi, Roozbeh and Abegg, Meinrad and Bruce, Caroline and Ferrier, Simon and Ford, Andrew and Guisan, Antoine and Hijmans, Robert J. and Huettmann, Falk and Lohmann, Lucia and Loiselle, Bette and Moritz, Craig and Overton, Jake and Peterson, A. Townsend and Phillips, Steven and Richardson, Karen and Williams, Stephen E. and Wiser, Susan K. and Wohlgemuth, Thomas and Zimmermann, Niklaus E.},
  title   = {Presence-Only and Presence-Absence Data for Comparing Species Distribution Modeling Methods},
  journal = {Biodiversity Informatics},
  year    = {2020},
  volume  = {15},
  number  = {2},
  pages   = {69--80}
}

@inproceedings{elkan2008learning,
  author    = {Elkan, Charles and Noto, Keith},
  title     = {Learning Classifiers From Only Positive and Unlabeled Data},
  booktitle = {Proceedings of the 14th {ACM} {SIGKDD} International Conference on Knowledge Discovery and Data Mining},
  year      = {2008},
  publisher = {Association for Computing Machinery},
  address   = {New York, NY},
  pages     = {213--220}
}

@article{kohler2021rate,
  author  = {Kohler, Michael and Langer, Sophie},
  title   = {On the Rate of Convergence of Fully Connected Deep Neural Network Regression Estimates},
  journal = {The Annals of Statistics},
  year    = {2021},
  volume  = {49},
  number  = {4},
  pages   = {2231--2249}
}

@article{lancaster1996case,
  author  = {Lancaster, Tony and Imbens, Guido W.},
  title   = {Case-Control Studies With Contaminated Controls},
  journal = {Journal of Econometrics},
  year    = {1996},
  volume  = {71},
  number  = {1--2},
  pages   = {145--160}
}

@article{liu2025positive,
  author  = {Liu, Siyan and Yeh, Chi-Kuang and Zhang, Xin and Tian, Qinglong and Li, Pengfei},
  title   = {Positive and Unlabeled Data: Model, Estimation, Inference, and Classification},
  journal = {Journal of the American Statistical Association},
  year    = {2025},
  volume  = {120},
  number  = {552},
  pages   = {2547--2558}
}

@article{murphy2000profile,
  author  = {Murphy, S. A. and van der Vaart, A. W.},
  title   = {On Profile Likelihood},
  journal = {Journal of the American Statistical Association},
  year    = {2000},
  volume  = {95},
  number  = {450},
  pages   = {449--465}
}

@inproceedings{ramaswamy2016mixture,
  author    = {Ramaswamy, Harish G. and Scott, Clayton and Tewari, Ambuj},
  title     = {Mixture Proportion Estimation via Kernel Embeddings of Distributions},
  booktitle = {Proceedings of the 33rd International Conference on Machine Learning},
  editor    = {Balcan, Maria Florina and Weinberger, Kilian Q.},
  series    = {Proceedings of Machine Learning Research},
  year      = {2016},
  volume    = {48},
  publisher = {PMLR},
  address   = {New York, NY},
  pages     = {2052--2060}
}

@article{sang2025additive,
  author  = {Sang, Peijun and Sun, Yifan and Tian, Qinglong and Zeng, Donglin and Li, Pengfei},
  title   = {Modelling Positive and Unlabelled Data With a Generalized Additive Density Ratio Model},
  journal = {Journal of the Royal Statistical Society Series B: Statistical Methodology},
  year    = {2026},
  note    = {qkag130}
}

@article{schmidthieber2020nonparametric,
  author  = {Schmidt-Hieber, Johannes},
  title   = {Nonparametric Regression Using Deep Neural Networks With {ReLU} Activation Function},
  journal = {The Annals of Statistics},
  year    = {2020},
  volume  = {48},
  number  = {4},
  pages   = {1875--1897}
}

@inproceedings{scott2015rate,
  author    = {Scott, Clayton},
  title     = {A Rate of Convergence for Mixture Proportion Estimation, With Application to Learning From Noisy Labels},
  booktitle = {Proceedings of the Eighteenth International Conference on Artificial Intelligence and Statistics},
  editor    = {Lebanon, Guy and Vishwanathan, S. V. N.},
  series    = {Proceedings of Machine Learning Research},
  year      = {2015},
  volume    = {38},
  publisher = {PMLR},
  address   = {San Diego, CA},
  pages     = {838--846}
}

@article{song2020pulasso,
  author  = {Song, Hyebin and Raskutti, Garvesh},
  title   = {{PUlasso}: High-Dimensional Variable Selection With Presence-Only Data},
  journal = {Journal of the American Statistical Association},
  year    = {2020},
  volume  = {115},
  number  = {529},
  pages   = {334--347}
}

@article{yan2025deep,
  author  = {Yan, Shunxing and Yao, Fang and Zhou, Hang},
  title   = {Deep Regression for Repeated Measurements},
  journal = {Journal of the American Statistical Association},
  year    = {2025},
  volume  = {120},
  number  = {552},
  pages   = {2461--2472}
}

@misc{yan2025semiparametric,
  author       = {Yan, Shunxing and Chen, Ziyuan and Yao, Fang},
  title        = {Semiparametric {M}-Estimation With Overparameterized Neural Networks},
  year         = {2025},
  howpublished = {{arXiv}:2504.19089}
}

@inproceedings{Yin2019,
  author    = {Yin, Penghang and Lyu, Jiancheng and Zhang, Shuai and Osher, Stanley and Qi, Yingyong and Xin, Jack},
  title     = {Understanding Straight-Through Estimator in Training Activation Quantized Neural Nets},
  booktitle = {Seventh International Conference on Learning Representations},
  year      = {2019},
  address   = {New Orleans, LA}
}

\end{document}